\documentclass[%
 aps,
 amsmath,amssymb,
 reprint,%
]{revtex4-2}
\usepackage{graphicx}
\usepackage{dcolumn}
\usepackage{bm}

\usepackage[utf8]{inputenc}
\usepackage[T1]{fontenc}
\usepackage{mathptmx}
\usepackage{etoolbox}

\makeatletter
\def\@email#1#2{%
 \endgroup
 \patchcmd{\titleblock@produce}
  {\frontmatter@RRAPformat}
  {\frontmatter@RRAPformat{\produce@RRAP{*#1\href{mailto:#2}{#2}}}\frontmatter@RRAPformat}
  {}{}
}
\makeatother
\begin{document}
                                                                                                                                                                                                                                                                                                                                                                                                                                                                                                                                                                                                                                                                                                                                                                                                                                                                                                                                                                                                                                                                                                                                                                                                                                                                                                                                                                                                                                                                                                                                                                                                                                                                                                                                                                                                                                                                                                                                                     
\title{
Lateral-tunneling-induced nonlinearity in graphene micro–nanoribbon metasurfaces for terahertz detection and frequency doubling
}
\author{V.~Ryzhii$^{1,2*}$, M.~Ryzhii$^{3}$, R.~Rawat$^{1,4}$, C.~Tang$^{1,2}$, 
and T. Otsuji$^{5,6}$}
\address{
$^1$Frontier Research Institute for Interdisciplinary Sciences, Tohoku University, Sendai 980-8578,
Japan\\
$^2$
Research Institute of Electrical Communication, Tohoku University, Sendai 980-8577,
Japan\\
$^3$
School of Computer Science and Engineering, University of Aizu, Aizu-Wakamatsu 965-8580, Japan\\
$^4$
Department of Pure and
 Applied Physics, Waseda University,  Tokyo 169-8555, Japan\\
$^5$Center of Excellence ENSEMBLE3, Warsaw 01-919,
 Poland\\
$^6$ UNIPRESS Institute of High Pressure Physics of the Polish Academy of Sciences, Warsaw, Poland\\
*{Authors to whom correspondence should be addressed: vryzhi@gmail.com; tang.chao.c4@tohoku.ac.jp)}}

\begin{abstract}
We investigate the effect of the lateral carrier  tunneling through the 
array of graphene nanoribbons (GNRs) connecting interdigitated graphene microribbons (GMRs) on the characteristics of terahertz (THz) photodetectors and frequency multipliers based on
the GMR/GNR/GMR metasurfaces.
The analysis accounts for the nonuniform electrostatic potential produced by the blade-like GMR geometry, the Dirac-like carrier spectrum, and spatial fluctuations of the GNR energy gap.
We derive the inter-GMR current and its voltage derivatives as  functions of applied voltage for different  carrier temperatures. 
The nonlinearity of these characteristics  determines the GMR/GNR/GMR THz detector responsivity associated with the rectification and the efficiency of the THz signal frequency multiplication.
The inter-GMR nonuniform  potential distributions in the metasurfaces under consideration substantially affect the tunneling trajectory and produce a stronger voltage dependence of the tunneling transparency than a linear potential profile. 
We further 
study the role of  spatial fluctuations in GNR energy gap
on the tunneling current accounting for the exponential dependence of  tunneling transparency on these fluctuations and evaluate 
the
acceptable energy gap  spread.  
The specifics of the tunneling  effects, which  can  significantly  improve in the performance of  THz detectors and frequency multipliers  (as well as  lateral-tunneling field-effect devices) based on the GMR/GNR/GMR metasurfaces, are relevant to their optimization. 
\end{abstract}


\maketitle

\section{Introduction}

The metasurfaces consisting of  interdigitated  microribbons (GMRs), i.e., graphene strips, connected with an array of graphene nanoribbons (GNRs) constituting sufficiently  narrow graphene strips with the open bandgap,  with the structures shown in Fig. 1 are promising  for a variety of electronic and optoelectronic devices.
The operation of these devices is associated with energy barriers formed in the GNRs due to the carrier confinement in the transverse direction,~\cite{1,2,3,4,5,6,7} which control the tunneling and thermionic  currents between the GMRs.
The device structures with the graphene metasurfaces
can be fabricated  using various techniques, in particular, by
perforating uniform graphene  layers.~\cite{8,9,10,11,12,13,14,15,16,17,18,19}

The thermionic and tunneling transparency 
of the GNR barriers 
dependent
on the inter-GMR voltage or the gate voltage
is crucial for the operation 
of the radiation detectors of different types
and field-effect  transistors.~\cite{20,21,22,23,24,25,26,27,28,29,30}

In this paper, we study the tunneling processes (including the thermo-assisted mechanisms) in the GMR/GNR/GMR metasurfaces and their effects on the current-voltage and current-temperature characteristics and their properties, which determine the  terahertz (THz) detection and frequency multiplication (in particular, the frequency doubling). 
We account for the following crucial features of the GMR/GNR/GMR metasurfaces crucial for the relevant devices :\\
(i) sharp GMR/GNR junctions (in contrast to the metasurfaces with the GNRs formed by the "o-shaped" perforations~\cite{14,15,16,17});\\
(ii) nonuniform tunneling barrier shape due to the two-dimensional electric potential distribution associated with the blade-like GMR edges~\cite{31,32,33,34,35};\\
(iii) specific ("relativistic")
 carrier energy spectrum in both the GMRs and GNRs as in the case of relativistic tunneling (see, for example, ~Refs. [36] and [37] and references therein);\\
 (iv) spatial variations (fluctuations) of the GNR width leading to variations in the GNR energy gap and affecting  the barrier height  at the GMR/GNR contacts.\\
 
 These features affect the tunneling length under the barriers, which determines the barrier tunneling transparency
 as a function of the inter-GMR voltage $V$ (the voltage across the GNRs).

Considering the above, we calculate the inter-GMR current $J/N$ (normalized by the number, $N$,  of the GNRs connecting each pair of the GMRs) and its derivatives $\beta = (1/2)d^2 (J/N)/d V^2$  and $\gamma = d(J/N)/dT$ as functions of the applied voltage $V$ and the carrier temperature $T$ in the GMRs. 

The most crucial  characteristics of the THz devices in question, namely
the responsivity, ${\cal R}_{\omega}$, associated with  the rectification of the incoming
THz radiation and  the efficiency, ${\cal M}_{\omega}$, of the impinging signal frequency doubling (the second harmonic generation) are proportional to the nonlinearity parameter $\beta$ as well as  the  carrier flight-time and 
 plasmonic resonant factors, $F_{\omega}$ and
$P_{\omega}$:~\cite{23,24,25,26,27}

\begin{eqnarray}\label{eq1}
{\cal R}_{\omega}
 \propto {\cal M}_{\omega} \propto \beta\,F_{\omega}P_{\omega}.
\end{eqnarray} 
The flight-time and plasmonic resonant factors are determined by
the time of the carrier flight delay $\tau_{fl}$ between the GMRs 
and plasmonic frequency $\Omega_{pl}$. These factors  govern the device frequency characteristics, in particular, their  roll-off at elevated frequencies and the resonant response (see, for example, Refs. 24 and 30 and the references therein).
In the case of hot-carrier bolometric mechanism of operation,
the detection and frequency doubling are controlled 
by the thermal sensitivity parameter $\gamma$~\cite{24,38}.

Since  
the parameters $\beta$  and $\gamma$ essentially 
 determine the performance of the THz devices in question, while the plasmonic and time-delay effects in the GMR/GNR/GMR metasurfaces we considered previously,  our present study is focused on the evaluation of these parameters.
We show that the tunneling features of the GMR/GNR/GMR metasurfaces
under consideration  substantially affect $\beta$ and, therefore , are important for the ultimate
device characteristics and their optimization.

\begin{figure}
{\includegraphics[width=8.0cm]{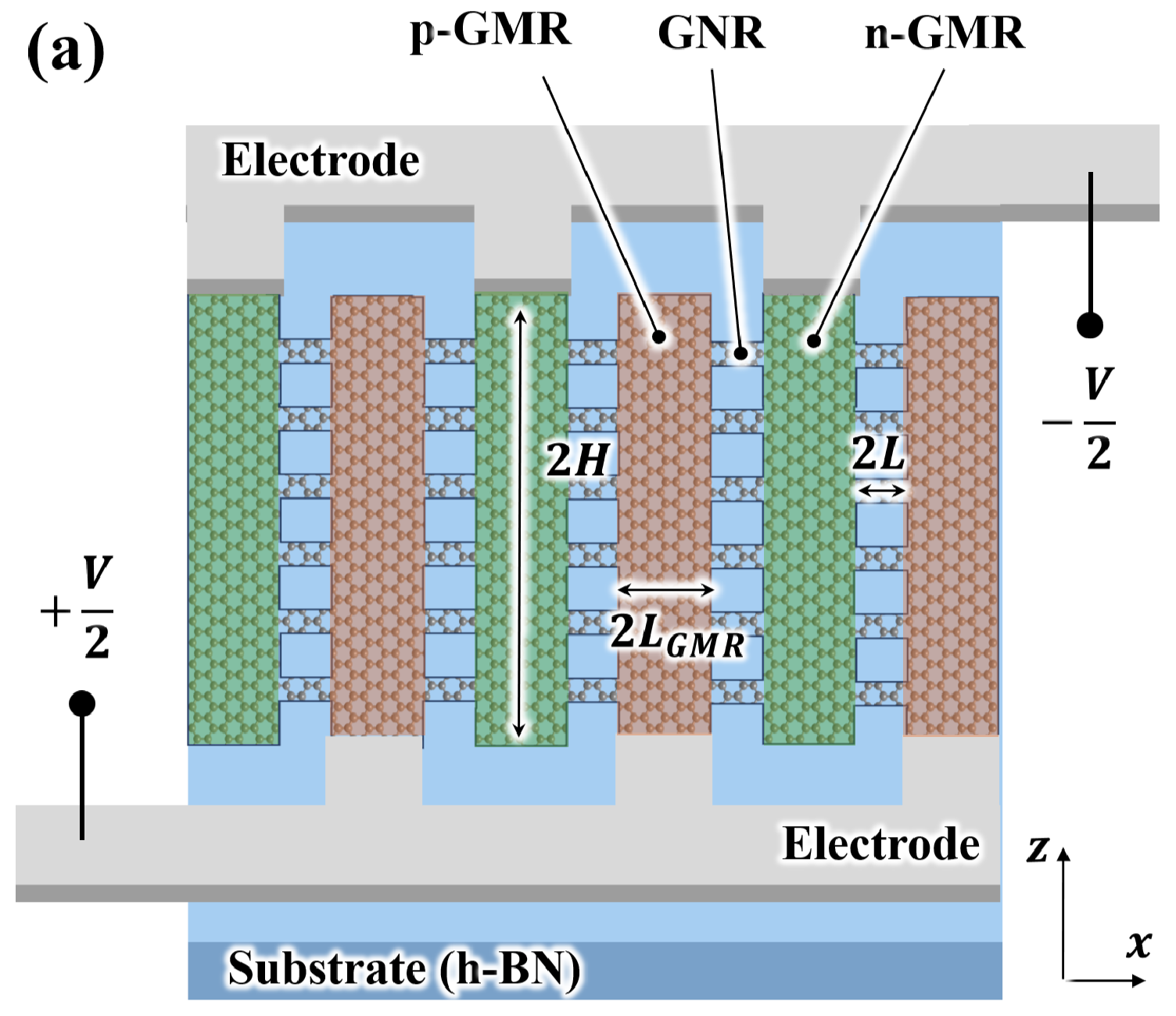}}\\
{\includegraphics[width=7.0cm]{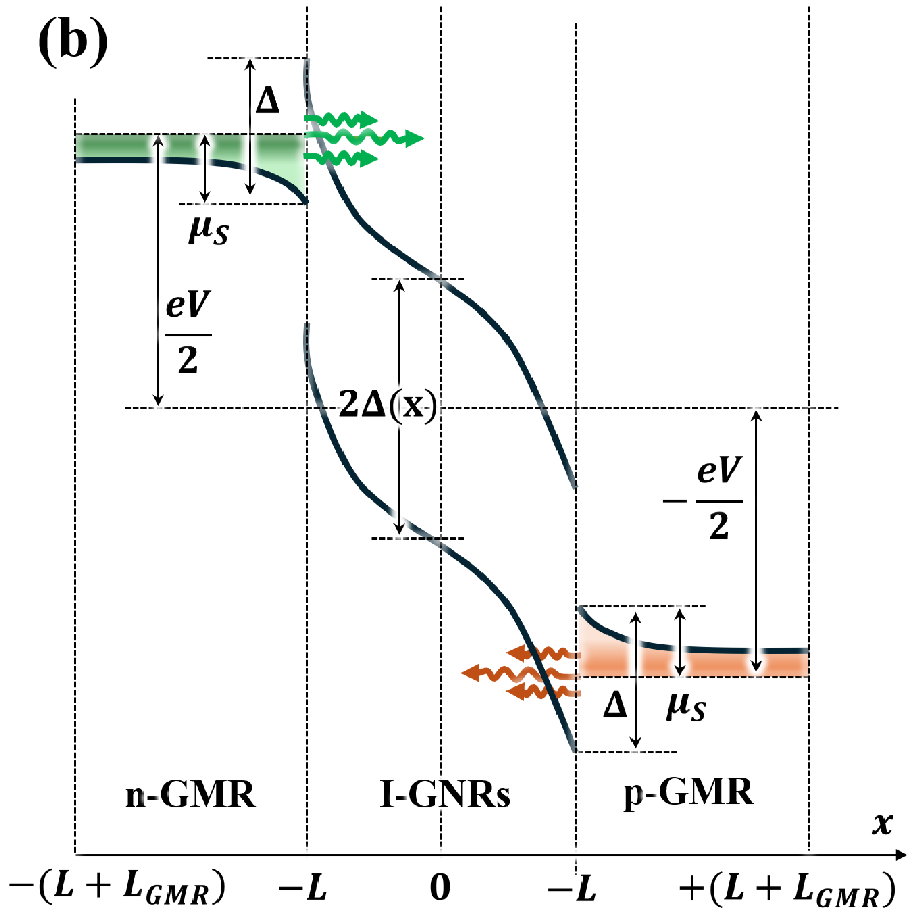}}
\caption{Schematic of (a) GMR/GNR/GMR metasurface   and (b) its  band diagram (one GMR/GNR/GMR period) at the bias voltage $V$
with $\Delta = \Delta|_{x= \pm L}$.  Wavy arrows show the carrier tunneling paths.
}
\label{fig1}
\end{figure}
\section{GMR/GNR  structure  and  electrostatic potential}

Figure~1(a) shows  the GMR/GNR/GMR metasurface structure under consideration. 
The GMR ends are  supplied by the side contacts between which the bias voltage $V$ is applied.
 The quantization of the carrier spectra in the GNRs results in forming the energy barriers limiting the carrier transport between the GMRs and, therefore, an elevated
 resistance of the bridges. Figure 1(b) shows the GMR/GNR/GMR metasurface band diagram under the inter-GMR voltage $V$. We assume that the GNR width,
$W$, is 
 substantially smaller than  the spacing between them  so that the overlap of the states in the neighboring GNRs is insignificant ($W \ll 2H/N$, where $2H$ is the GMR length and $N$ is the number of the GNRs
 between the neighboring GMRs).
 In such  GMR/GNR/GMR metasurfaces, the bias voltage induces the two-dimensional electron and hole gases (2DEG and 2DHG) in the GMRs leading to the formation  the n-GMR/I-GNR/n-GMR junction (or several p-I-n junctions in series). The conductance of the metasurface under consideration is associated with  holes from the p-GMR passing through the barrier in the  I-GNR and being collected by the n-GMR and with  electrons in the n-GMR transferred in the opposite direction.

The 2D electron and hole  energy spectra in the GMRs
and 1D energy spectra in the GNRs are given by

\begin{eqnarray}\label{eq2}
\varepsilon^{p,n} = \mp v_W\sqrt{p_x^2 + p_z^2},\qquad \varepsilon^{p,n} = \mp \sqrt{\Delta^2 + v_W^2p_x^2},
\end{eqnarray} 
respectively. 
Here $\Delta(x) = \Delta = const$ is the half-energy gap in the GNRs  with the width $W$ (associated with the carrier spectra  quantization due to the localization perpendicular to the GNRs and the pertinent bandgap opening equal to $2\Delta$), $v_W$ is the carrier velocity in graphene,
 $p_x$ and $p_z$ are the carrier momentum components in the GMR plane, and $p_x$ is the carrier momenta along the GNRs.

Since the bias voltage $V$ drops primarily  across the GNRs ($ |x| \leq L$),
the potential profiles of the conduction ("-")and valence ("+") bands in the GMRs
 $\varphi^{\mp} = \varphi^{\mp}(x)$ (counted from the GMR Dirac point in the absence of the applied voltage)  and the electric-field distribution $E =E(x)$
 are given by (see, for example,~\cite{31,32,33}) 

\begin{eqnarray}\label{eq3}
e\varphi^{\mp} = \pm\Delta \pm\frac{2eU}{\pi}\sin^{-1}\biggl(\frac{x}{L}\biggr), \qquad E = \frac{2U}{\pi}\frac{1}{\sqrt{L^2- x^2}}.
\end{eqnarray} 
Here $U = V/2 -\mu/e$, $\mu$ is the electrically induced carrier Fermi energy determined by the applied voltage $V$ at the GMR edges, $2L$ is the length of the GNRs, and
$2L_{GMR}$ is the GMR width. The electric-field spatial distributions 
exhibit
 the 
   divergence 
at the GMR edges $x = \mp L$ associated with 
the GMR blade-like shape.

We consider the range of sufficiently large voltages ($U  > \Delta/2e$ (i.e., $V -e\mu/e > \Delta/2e$), in which the energy barrier in the GNRs
has the triangular shape.

We estimate the carrier Fermi energy $\mu$ counted from the Dirac points in the GMRs
as a function of the bias voltage $V$ and the carrier temperature $T$ (which is, generally,  different from the lattice temperature $T_0$ due to the Peltier heating of the carriers in the GMRs by the carriers passing the GNRs~\cite{23,24,25,26}), using the following interpolation:~\cite{25}
 
\begin{eqnarray}\label{eq4}
 \mu \simeq\frac{e\sqrt{V_{GMR}V}}
 {1 + (2k_BT/e\sqrt{V_{GMR}V})}.      
\end{eqnarray}
Here, 
$V_{GMR} = [\pi\,C_{GMR}\hbar^2v_W^2/2e^3L_{GMR}]$
 is the voltage characterizing the degeneracy level  of the 2D electron and hole systems electrically induced in the pertinent GMRs, 
with  $C_{GMR}$,  $k_B$, $\hbar$, and $e$
being 
 dimensionless inter-GMR capacitance of coplanar GMRs per GMR unit length,
  the Boltzmann constant,  the reduced Planck constant, and the carrier charge, respectively.
 Considering  the GMR blade-like shape, we use the following formula:~\cite{33}
$C_{GMR} =  
[(\kappa_S+1)/2\pi^2]{\overline C}$,
where =
$\kappa_S$ is the substrate dielectric constant, and 
 
 \begin{eqnarray}\label{eq_Cap}
 {\overline C} = (L_{GMR}/L)\tan^{-1}\biggl(\frac{1}{\sqrt{(L_{GMR}/L)^2 -1}}\biggr)\nonumber\\
 +\ln\biggl[(L_{GMR}/L) +\sqrt{(L_{GMR}/L)^2 -1}\biggr]\nonumber
 \end{eqnarray}
 is the form-factor weakly (logarithmically) dependent  on the ratio $L_{GMR}/L$.

\begin{figure*}
{\includegraphics[width=17.0cm]{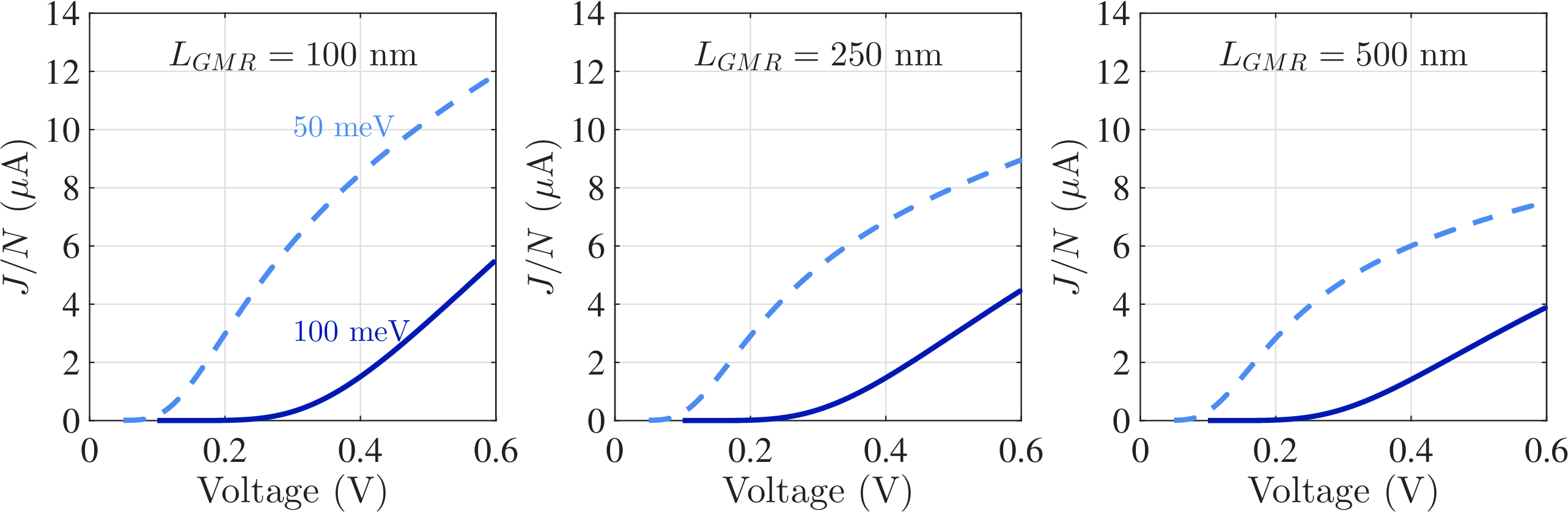}}
\caption{The current-voltage characteristics $J(V)/N$ normalized by the GNR number $N$ with the length  $L = 25$~nm,  $\Delta = 100$~meV (solid lines) and $\Delta = 50$~meV
(dashed lines),  and  $L_{GMR} = 100 - 500$~nm
( $T = 300$~K).
}
\label{fig2}
\end{figure*}

\begin{figure*}[t]
{\includegraphics[width=17.0cm]{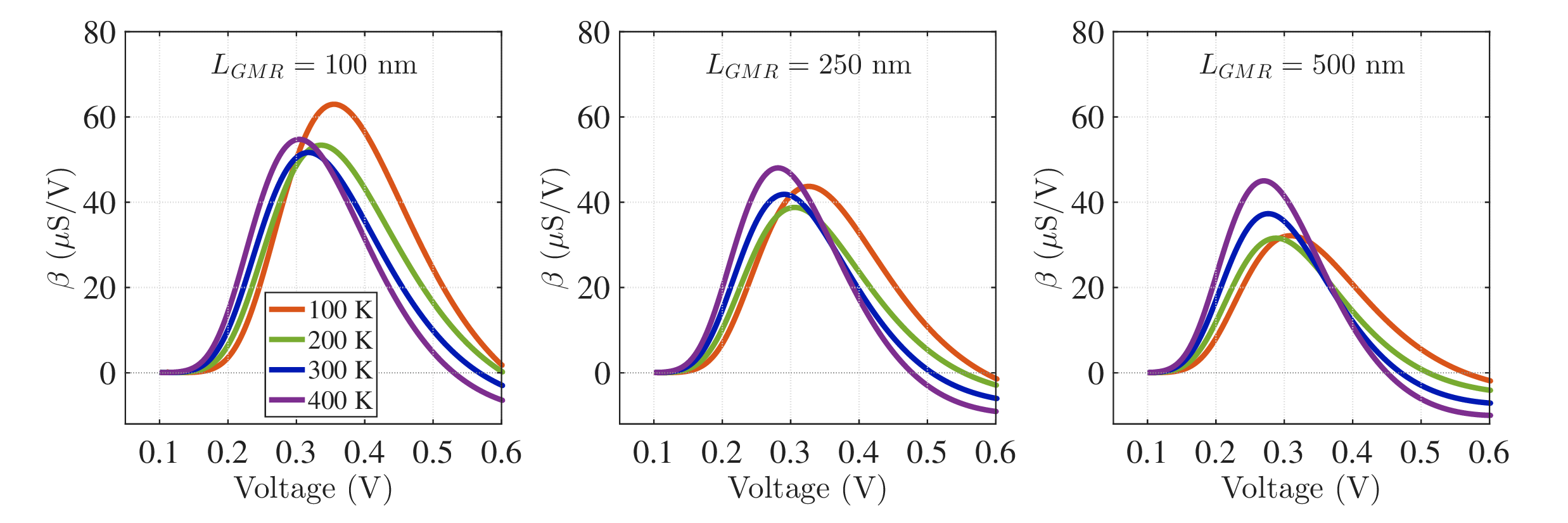}}
\caption{ The voltage dependence of the  nonlinearity parameter $\beta$ for  $\Delta = 100$~meV, and  $L_{GMR} = 100 - 500$~nm
at different 
 temperatures~$T$.
}
\label{fig3}
\end{figure*}

\begin{figure*}
{\includegraphics[width=17.0cm]{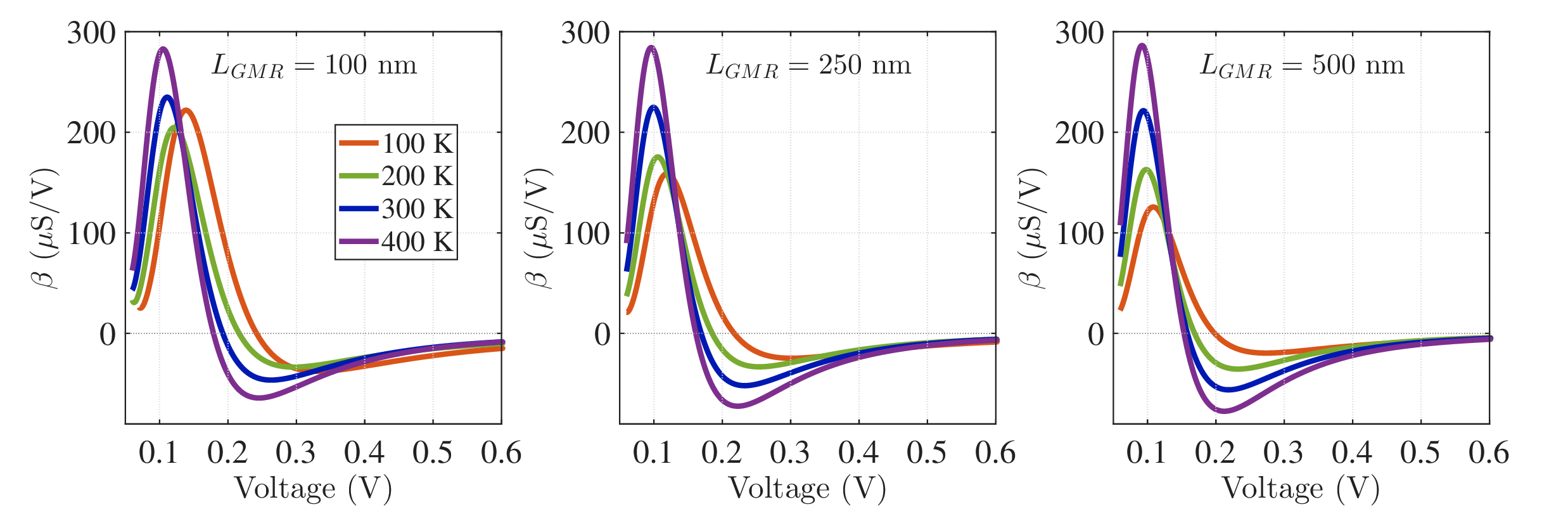}}
\caption{ The same as in Fig. 3 but for $\Delta = 50$~meV.
}
\label{fig4}
\end{figure*}

\section{Inter-GMR tunneling  current}

Since the band offsets between the GMRs and the substrate material is substantially larger
than that between the GMRs and GNRs, the inter-GMR tunneling through the substrate 
is neglected.

We limit our consideration to relatively high voltages corresponding to $eV - 2\mu \gtrsim \Delta$. In this voltage range, the barriers in the GNRs for the electrons and holes have a quasi-triangular    
 shape [as seen in Fig.~1(a)]. 
At such voltages, it is practical to neglect the reverse currents (the electron current from the p-GMRs and the hole current from the n-GMRs) and the thermionic currents by the carriers with the energies above the barriers ($\varepsilon >\Delta$). The possible role of the thermionic current is discussed in Sec.~IX.

Accounting for the 1D character of  carrier transport across the GNRs
 and the 2D character of the holes and electrons in the GMRs and their thermal spread, the electron-hole current between the couple of the 
 neighboring GMRs via $N$ GNRs is presented as
 
 \begin{widetext}
\begin{eqnarray}\label{eq5}
J = \frac{4eN}{\pi\hbar}\int_0^{\Delta}d\varepsilon\frac{T(\varepsilon, V)}{\exp[(\varepsilon - \mu)/k_BT]+1}.
\end{eqnarray}
Here

\begin{eqnarray}\label{eq6}
T(\varepsilon,V) = \exp\Biggl\{
- \frac{2\Delta}{\hbar\,v_W}\int_{x_0(\varepsilon)}^Ldx\sqrt{1 - \biggl[
\frac{ \varepsilon + eU-\displaystyle\frac{2eU}{\pi}\sin^{-1}\biggl(\frac{x}{L}\biggr)}
{\Delta
}\biggr]^2}
\Biggr\}
\end{eqnarray}
\end{widetext}
is the carrier tunneling transparency (of the quasi-triangular barrier)
and
$x_0(\varepsilon)$ is the tunneling point for the carriers with energy $\varepsilon$: 
$e\varphi(x_0(\varepsilon))  = \varepsilon +eU$.
Consequently, 
$x_0(\varepsilon) =\pm L \cos[\pi(\Delta - \varepsilon)/2eU]$. At $eU = \Delta$, $x_0  = x_0(0)= 0$ for electrons and holes, respectively, having the energy $\varepsilon = 0$.  
 Hence, the tunneling length, $x_{tunn}(\varepsilon) =L -|x_0|$, under the barriers  with the energy $\varepsilon$  adjacent to
 the GMR/GNR and GNR/GMR  interfaces ($0 \leq \varepsilon < \Delta$) and the maximal tunneling length $x_{tunn} = x_{tunn}$ ($\varepsilon = 0$)
 are equal to 
 
 \begin{eqnarray}\label{eq7}
\frac{ x_{tunn}(\varepsilon)}{L} \simeq  1 -\cos\biggl(\frac{\pi(\Delta - \varepsilon)}{2eU}\biggr)= 2\sin^2\biggl(\frac{\pi(\Delta-\varepsilon)}{4eU}\biggr),
\end{eqnarray}

\begin{eqnarray}\label{eq8}
\frac{ x_{tunn}}{L} \simeq  1 -\cos\biggl(\frac{\pi\Delta}{2eU}\biggr)= 2\sin^2\biggl(\frac{\pi\Delta}{4eU}\biggr),
\end{eqnarray}
respectively.

Equation~(6) yields 

\begin{eqnarray}\label{eq9}
T(\varepsilon, V)=
\exp\biggl\{
-\biggl(\frac{\pi\Delta^2\,L}{\hbar\,v_WeU}\biggr)\nonumber\\
\times
\int_{\varepsilon/\Delta}^1
d\psi\sin\biggl[\frac{\pi\Delta(\psi - \varepsilon/\Delta)}{2eU}\biggr]
\sqrt{1-\psi^2}
\biggr\}\nonumber\\
= 
\exp\biggl\{
-\biggl[\frac{2\pi\Delta^2\,L}{\hbar\,v_We(V - 2\mu)}\biggr]\nonumber\\
\times
\int_{\varepsilon/\Delta}^1
d\psi\sin\biggl[\frac{\pi\Delta(\psi- \varepsilon/\Delta)}{(eV - 2\mu)}\biggr]
\sqrt{1-\psi^2}
\biggr\}.
\end{eqnarray}
The sinus factor in the tunneling exponent [under the integral in Eqs. (8)] is associated with  the nonlinearity of the potential distribution across the GNRs associated, in turn,  with the blade-line shape of the GMRs [see Eq.~(2)]. The latter leads to a faster decrease in the tunneling length under the barrier $x_{tunn} = L - x_0$
and, hence, a higher tunneling transparency 
and carrier energy
with increasing voltage. This leads to steeper current-voltage characteristics
 compared to the case of the linear potential in the GNRs (see below).

\begin{table}[b]
\centering 
\vspace{2mm}
\begin{tabular}{c|c|c|c|c|c|c}
\hline
 & Sample&  $L_{GMR}$, nm& $\Delta$, meV&  $C_{GMR}$ & $ V_{GMR}$, mW 
\\
\hline
   &I&100&100&0.760&3.243&\\
\hline
 &II&250&100&0.405& 1.730 \\
\hline
 &III&500&100&0.253& 1.081& \\
\hline
   &IV&100&50&0.760&3.243&\\
\hline
 &V&250&50&0.405&1.730& \\
\hline
 &VI&500&50&0.253&1.081& \\
\hline
\end{tabular}
\caption{\label{table} Main structural  parameters ($L = 25$~nm and $\kappa_S = 4$).} 
\end{table}

\section{Current-voltage characteristics and  nonlinearity parameter}

Using Eqs.~(5) - (8), we calculated numerically the inter-GMR current-voltage characteristics $J/N $ (per one GNR) and the  parameter $ \beta$ characterizing the nonlinearity of these characteristics  for different GMS structural parameters ($\Delta$  and $L_{GMR}$) and carrier temperatures $T$. 
Figure~2 shows the $J(V)/N $ relations for different structural parameters and $T = 300$~K.
Here and below, the common structural parameters are assumed to be $L = 25$~nm and $\kappa_S = 4$, while other parameters corresponding to different device samples are listed in Table~I.

As seen from Fig. 2, the inter-GMR current increases steeply (exponentially)
in the range of relatively  low
voltages and  slows  down at higher voltages. The latter is associated with the
tendency of  tunneling transparency to saturate with increasing voltage
(due to a decrease in the tunneling length). As seen from comparing
of the current-voltage characteristics calculated for different GNR band gaps (the dashed and solid lines),
a decrease in $\Delta$ leads to the natural increase in the inter-GMR current.
The slowing of  the current-voltage dependence  with 
increasing GMR width is attributed to an increase in   $C_{GMR}$,  a sublinear function of $L_{GMR}$ accompanied with a decrease in 
 the average carrier density proportional to  $L_{GMR}^{-1}$. As a result, the Fermi energy drops with increasing $L_{GMR}$ at fixed voltage $V$ [in line with Eq.~(4)],
and, hence, the effective barrier height $\Delta-\mu$ rises (see Fig.~1b).

Figures~3 and 4 show the voltage dependences of the nonlinearity parameter $\beta$. 
As seen from these figures, the nonlinearity parameter exhibits a pronounced maximum at a certain voltage. This maximum can be explained by an exponential rise of the tunneling transparency at relatively low voltages and  saturation of its  exponential factor at the elevated voltages.  The temperature dependence of the nonlinearity parameter is associated with the pertinent dependence of the tunneling current
described by Eq.~(5) and the temperature dependence of the Fermi energy given by Eq.~4.

\section{Effect of  barrier shape}

Next, compare   the voltage dependences of $J/N$ and $\beta$ obtained above, 
accounting for the specifics of the essentially non-uniform potential and electric-field distributions given by Eq.~(3), with those for the linear 
 potential distribution and constant electric field in the GNRs.
 The linear potential distribution can be  approximately prescribed to the situation when single GMRs
are replaced by vertically non-Bernal-stacked multiple GMRs with a stack thickness substantially exceeding that of a single GMR ($\sim$ 0.4~nm). A similar situation can be 
 be observed in GMR/GNR/GMR metasurface  structures formed by perforation procedures, which result in smooth holes between the GNRs. 
 In the latter case, GNR width varies from its maximum value in the vicinity of the GMR/GNR and GNR/GMR interfaces to its minimum along the GNR main part.

In the latter case, the tunneling transparency is given by~\cite{23}

\begin{eqnarray}\label{eq10}
T^*(\varepsilon, V)\simeq
\exp\biggl[-\frac{2\Delta}{\hbar\,v_W}
\int_{x_0^*}^L dx
\sqrt{1- \biggl(\frac{\Delta-\varepsilon - eU(1 - x/L)}{\Delta}\biggr)^2}\nonumber\\
= \exp\biggl[-\frac{4\Delta^2L}{\hbar\,v_W (eV- 2\mu)}
\int_{\varepsilon/\Delta}^1 d\psi
\sqrt{1- \psi^2}.
\nonumber\\
\end{eqnarray}
Equation~(10) corresponds to  the tunneling length at $0 \leq \varepsilon < \Delta$ and $\varepsilon = 0$ given by
 
\begin{eqnarray}\label{eq11}
x_{tunn}^* = L \frac{(\Delta - \varepsilon)}{eU},
\end{eqnarray}

\begin{eqnarray}\label{eq12}
x_{tunn}^* = L \frac{\Delta}{eU}.
\end{eqnarray}

Formula~(10) yields  
expression for the tunneling transparency different from that given by Eq.~(9). This results in a difference in the current-voltage characteristics calculated using Eqs.~(5)  and   with Eqs. (9) and (10).

In  Figs.~5 and 6, we compare the current-voltage characteristics $J/N$ and relevant voltage dependences of the nonlinearity parameter $\beta$ calculated accounting for  nonlinear and linear  potential distributions in the GNRs assuming the same structural parameters.
For adequacy, in the case of multiple vertically stacked GMR, $J^*$ and $\beta^*$ 
are calculated per one GMR in their stack.

As shown, the nonlinear potential distribution associated with  the blade-like  GMR shape leads to much steeper current-voltage characteristics
and, hence, 
  higher values of the inter-GMR differential conductance $\sigma = d (J/N)/dV$.
More crucial  is  that this enables markedly larger  
values  of $\beta$. This is attributed to a stronger thinning of the tunneling length
with increasing voltage in the former case.  
In particular, the comparison of the solid and dashed lines in the lower panels of Figs.~5 and 6 yields the ratio of the maximum nonlinearity
parameters  about   5  and 3. Comparing the voltage dependences
of $\beta$ in Figs.~5 and 6, one can see that the maxima of $\beta$ in the device
 with larger values of  $\Delta$ correspond to higher voltages.

The steeper current-voltage characteristics and higher values of the nonlinearity parameter in the case of nonlinear potential distribution in the GNR compared with the case of linear potential distribution are attributed to 
a smaller tunneling length $x_{tunn}(\varepsilon)$ than $x_{tunn}^*(\varepsilon)$ in an essential range of the carrier energy
and in a faster decrease in the former with increasing voltage.
In particular, Eqs.~(7) and (11) yield

\begin{eqnarray}\label{eq13}
\frac{x_{tunn}(\varepsilon)}{x_{tunn}^*(\varepsilon)} = \frac{2\sin^2[\pi(\Delta-\varepsilon)/4eU]}{[(\Delta-\varepsilon)/eU]},
\end{eqnarray}
where this ratio 
is less than unity at $U > \Delta -\varepsilon$.

\begin{figure}
{\includegraphics[width=7.0cm]{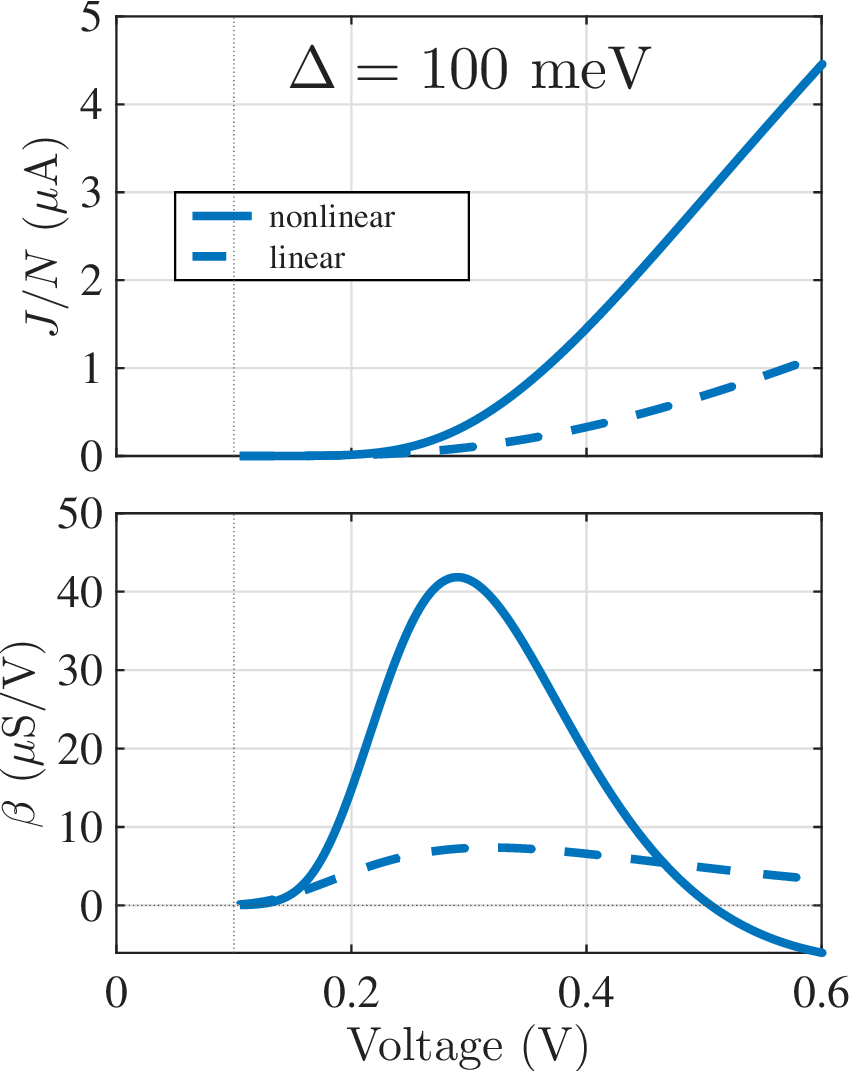}}
\caption{The current-voltage characteristics $J/N$ (upper panel) and
the voltage dependences of the nonlinearity parameter 
$\beta$ (lower
panel) calculated for a nonlinear potential distribution in GNRs (solid lines) and for  a linear distribution
(dashed lines): $\Delta = 100$~meV, $L= 25$~nm, $L_{GMR} = 250$~nm, and $T = 300$~K.}
\label{Fig5}
\end{figure}

\begin{figure}
{\includegraphics[width=7.0cm]{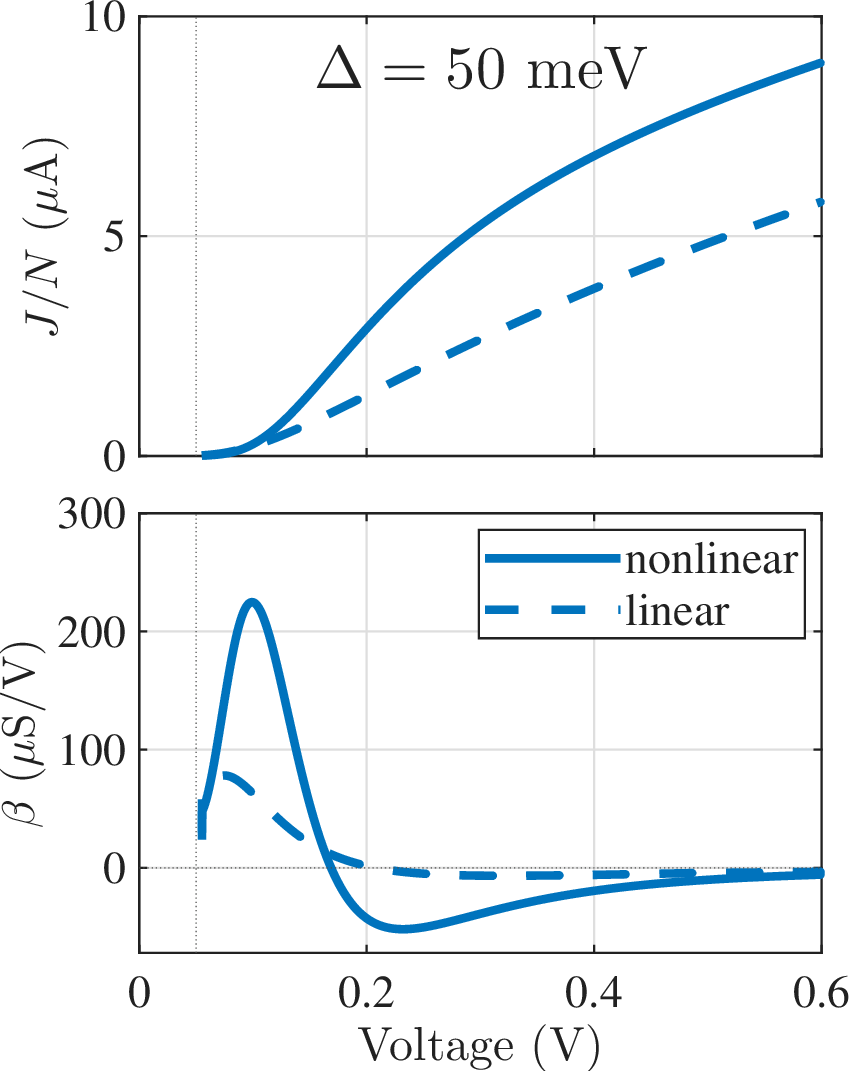}}
\caption{The same as in Fig. 5
 but for $\Delta = 50$~meV.
}
\label{Fig6}
\end{figure}

\section{Effect of thermo-assisted tunneling}

The tunneling transparency given by Eq.~(9) explicitly exhibits the dependence on the carrier energy. Since the fraction of carriers with energy above the Fermi level increases and  sub-barrier tunneling strengthens with increasing carrier energy, the current-voltage characteristics are sensitive to the carrier temperature. This phenomenon can be used for bolometric detection of the THz radiation heating the carriers in the GMRs.~\cite{21,24,27}
The variation of the tunneling current in the metasurfaces with  blade-like GMRs can be increased by  a thinning of the tunneling length in such devices.
 The related effect is characterized by the parameter $\gamma =d(J/N)/dT$,  which we refer to as the thermal sensitivity parameter. 
The steady-state  carrier temperature $T$
 is primarily determined by the inter-GMR dc current.

The variation of the inter-GMR current associated with the heating of the 2DES and 2DHS by the incident radiation can also be used for detection and frequency doubling. Such a hot-carrier bolometric mechanism, being relatively slow (compared to the rectification mechanism), is characterized by higher detection responsivity ${\cal R}_{\omega}$ and frequency doubling efficiency ${\cal M}_{\omega}$(see, for example, Ref.~24).

Figures~7 and 8 show the $\gamma$ versus $V$ relations calculated numerically using Eqs.~(5) - (8) considering the thermal spread of the tunneling carriers for the structural parameters corresponding to Figs.~3 and 4 assuming different values of the carrier temperature.

As seen from Figs.~3 and 4, an increase in the carrier temperature $T$ results in
a substantial rise in the parameter $\gamma$.

A  marked drop in  $\gamma$  with a lowering of $T$
in the case of tunneling nature of the inter-GMR current under consideration
can be effectively compensated by increasing  carrier energy relaxation time. The latter enables increasing sensitivity of the carrier temperature variations to
the signal component of the incident radiation.

\begin{figure}
{\includegraphics[width=7.0cm]{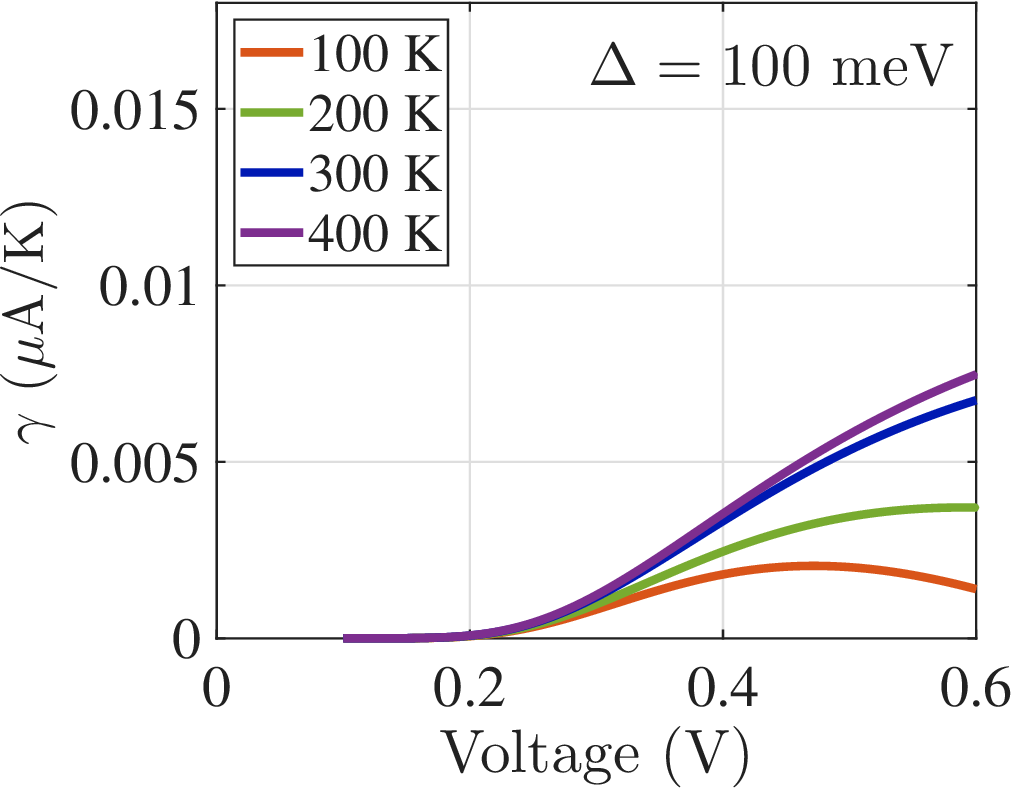}}
\caption{The voltage dependence of the temperature sensitivity parameter $ \gamma = d(J/N)/dT$ for $L_{GMR} = 500$~nm
and  $\Delta = 100$~meV at different temperatures.
}
\label{Fig7}
\end{figure}

\begin{figure}
{\includegraphics[width=7.0cm]{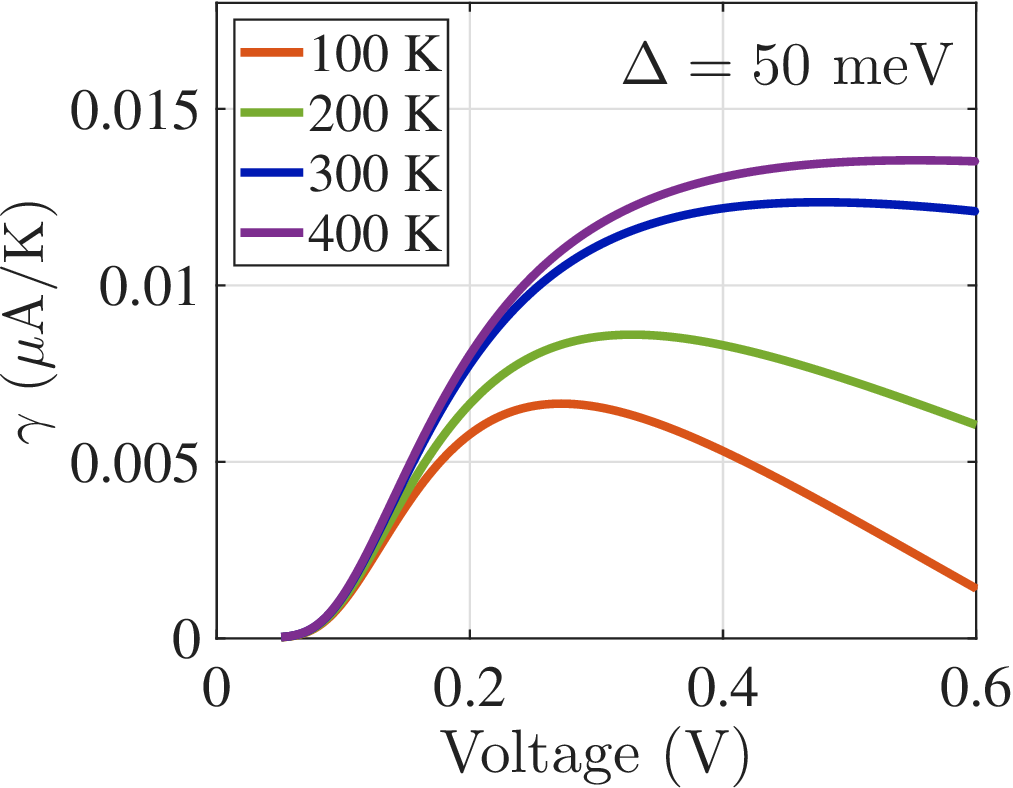}}
\caption{The same as in Fig.~7
 but for $\Delta = 50$~meV.
}
\label{Fig8}
\end{figure}

\section{Simplified analytical approach}

To obtain the current-voltage characteristics in closed analytical form, we consider the situation when $eV \gtrsim  \pi\Delta$ and $\Delta \gg  k_BT > \mu$.
At the voltages $V \simeq 0.3$~V corresponding to the maximum values of $\beta$ for the metasurface structure with $\Delta = 100$~meV and $L_{GMR} = 250$~nm, setting $T =300$~K, we obtain   $\mu \simeq  7$~meV.   Consequently, the ratios $\varepsilon/\Delta \simeq \mu/\Delta \simeq 0.07$ and  $k_BT/\Delta \simeq 0.25$. Accounting for the latter, in Eq.~(9) one can replace $\varepsilon/\Delta $ by zero and after the integration over $d\psi $ reduce this equation to

\begin{eqnarray}\label{eq14}
T(\varepsilon, V)\simeq
\exp\biggl\{
-\biggl(\frac{2\pi^2\Delta\,L}{3\hbar\,v_W}\biggr)\biggl(\frac{\Delta}{eV}\biggr)^2\biggl[1- \frac{1}{15}\biggl(\frac{\pi\Delta}{eV}
\biggr)^2\biggr]\biggr\}\nonumber\\
 \simeq
 \exp\biggl[
-\biggl(\frac{2\pi^2\Delta\,L}{3\hbar\,v_W}\biggr)\biggl(\frac{\Delta}{eV}\biggr)^2\biggr].
\end{eqnarray}
Here we considered that

\begin{eqnarray}\label{eq15}
\int_0^1d\psi \sin\biggl(\frac{\pi\Delta\psi}{eV
}\biggr)\sqrt{1-\psi^2}\nonumber\\
 \simeq \frac{1}{3}\biggl(\frac{\pi\Delta}{eV
}\biggr)\biggl[1- \frac{1}{15}\biggl(\frac{\pi\Delta}{eV
}\biggr)^2\biggr]
 \simeq  \frac{1}{3}\biggl(\frac{\pi\Delta}{eV
}\biggr).\nonumber 
\end{eqnarray}
In the limiting case under consideration, Eqs.~(5) and (14) result in the following simplified expression for the current-voltage characteristics

\begin{eqnarray}\label{eq15}
J \propto
\exp\biggl[-\biggl(\frac{V_{tunn}}{V}\biggr)^2\biggr],
\end{eqnarray}
where the characteristic tunneling voltage is given by

\begin{eqnarray}\label{eq16}
V_{tunn}=\sqrt{\frac{2\pi^2L\Delta}{3\hbar\,v_W}}
\biggl(\frac{\Delta}{e}\biggr)\propto \Delta^{3/2}.
\end{eqnarray}
For the parameters used in the above calculations, $V_{tunn} \simeq 0.5$~V.

In the case of linear potential distributions under the same assumptions, from Eqs.~(5) and (10), we obtain

\begin{eqnarray}\label{eq17}
T^*(\varepsilon, V)\simeq
\exp\biggl(
-\frac{\pi\Delta\,L}{\hbar\,v_W}\frac{\Delta}{eV}\biggr)
\end{eqnarray}
and 

\begin{eqnarray}\label{eq18}
J^* \propto
\exp\biggl(-\frac{V_{tunn}^*}{V}\biggr),
\end{eqnarray}
 where

\begin{eqnarray}\label{eq19}
V_{tunn}^* =
\biggl(\frac{\pi\Delta^2\,L}{\hbar\,v_We}\biggr) \propto \Delta^2.
\end{eqnarray}

For the same parameters as for $V_{tunn}$, Eq.~(19) yields $V_{tunn}^* \simeq  1.26$~V, i.e., $V_{tunn} < V_{tunn}^* $.

Comparing Eqs.~(15) and (18), one can see that a distinction in the potential distributions in the GNRs leads to a substantial
difference in the current-voltage characteristics: 
$J \propto \exp[-(V_{tunn}/V)^2]$ versus $J^* \propto \exp(- V_{tunn}^*/V)$. This, in particular, 
 allows revealing the
role of such factors as the shape of the potential distribution across the GNRs and  explains the pronounced difference in the voltage dependences of the nonlinearity parameter $\beta$ found numerically above (see Figs.~5 and 6).

\section{Effect of GNR energy-gap fluctuations}

In  Secs.~IV and V, we assumed that the GNR width $W$ is constant so that,
in line with Ref.~1 and subsequent works,
the GNR energy gap, being approximated by its dependence on the GNR width as d $\Delta \propto W^{-1}$, is independent of the coordinate along the GNR ($x$-coordinate). The variations of the GNR width lead to the variations (fluctuations)  of $\Delta$ and can affect the inter-GMR tunneling. The fluctuations of GNR  energy gap can also be caused by charge impurities. In the following we generalize our consideration (in line with Ref.~39) by accounting for the fluctuations of the energy gap $2\Delta(x)$ and, therefore,  
fluctuations of the energy barrier, in particular, at the GMR/GNR interfaces setting   

\begin{eqnarray}\label{eq20}
 W_n(x) = W(1 + \delta_n)
 \end{eqnarray}
and, hence,

\begin{eqnarray}\label{eq21} 
\Delta_n(x) = \Delta(1 -\delta_n).
 \end{eqnarray}
 Here $W_n$  is n-th GNR widths ($n=1,2,3,...N$) with $\delta_n$  characterizing the fluctuation amplitude  of the GNR width.
  
  In the  voltage range $V \gtrsim \Delta/e$,
the  fluctuations  essentially    affect  the GNR  band diagram in the vicinity of the GMR/GNR and GNR/GMR interfaces ($x \simeq \pm L)$, varying the tunneling length $ x_{tunn}$. 
In this case, one can use simplified expressions  given by Eqs.~(14) and (11).
  
Substituting $\Delta_n(x)$ from Eq.~(21) into Eqs.~(15) and (16),
for the tunneling  transparency of the n-th GNR  we obtain
 
\begin{eqnarray}\label{eq22}
T_n(\varepsilon, V)=\exp\biggl[
-\biggl(\frac{2\pi^2\Delta\,L}{3\hbar\,v_W}\biggr)\biggl(\frac{\Delta}{eV}\biggr)^2\biggr]
 {\cal  F}(V, \delta_n)
\end{eqnarray}
and the following formula for the inter-GMR current, $< J >$, 
between the couple of GMRs through the GNR array with  fluctuating geometrical parameters:

\begin{eqnarray}\label{eq23}
< J > = \frac{J}{N}\sum_{n=1}^N {\cal F}_n(V, \delta_n)
\end{eqnarray}
with $J$ being the current through the identical GNRs and 

\begin{eqnarray}\label{eq24}
{\cal F}_n(V, \delta_n) \simeq  
\exp\biggl(\frac{3V_{tunn}^2}{V^2}\delta_n\biggr).
\end{eqnarray}

Equation~(24) shows that at $\delta_n >0$ 
when $\Delta(\pm L) < \Delta $, the fluctuation factor 
${\cal F}(V, \delta_n) > 1$ (or even $\gg 1$), while at $\delta_n < 0$, one obtains ${\cal F}(V, \delta_n) < 1$.

For  definiteness, we assume that the probability of the fluctuations is given by the Gaussian distribution:

\begin{eqnarray}\label{eq25}
{\cal W}_n = \frac{\xi}{\sqrt{\pi}}\exp(-\xi^2\delta_n^2).
\end{eqnarray}
Here $\xi = W/w$,  where  $w$ is the characteristic amplitude of the width 
 of the GNR  variations (with $|\xi| > 1$).

After averaging  over $\delta_n$, 
from Eq.~(23)
we arrive at the following expression for 
the average inter-GMR current

\begin{eqnarray}\label{eq26}
< J > = J <{\cal F}(V)>
\end{eqnarray}
with

\begin{eqnarray}\label{eq27}
<{\cal F}(V)> = 
\frac{1}{\sqrt{\pi}}\int_{-\infty}^{\xi}dx\exp\biggl(\frac{3V_{tunn}^2}
{\xi}x -x^2\biggr).
\end{eqnarray}
being the fluctuation factor.

In the case of relatively small ($1/\xi = \Delta w/w   \ll 1$), Eq.~(22) yields

\begin{eqnarray}\label{eq28}
{\cal F}
\simeq \exp\biggl[\biggl(\frac{3V_{tunn}^2}{2V^2}\frac{1}{\xi}\biggr)^2\biggr].
\end{eqnarray}

Accounting for Eqs.~(15), (26), and  (28), we obtain the following formula for the 
current-voltage characteristics (in the range of elevated voltages $V \gtrsim \Delta/e$):

\begin{eqnarray}\label{eq29}
< J > \propto
\exp\biggl[-\biggl(\frac{V_{tunn}}{V}\biggr)^2\biggr]
\exp\biggl[\biggl(\frac{3V_{tunn}^2}{2V^2}\frac{1}{\xi}\biggr)^2\biggr].
\end{eqnarray}

According to Eq.~(29), the spread in the GNR widths and, therefore, in the  energy barrier heights at the GMR/GNR and GNR/GMR interfaces somewhat increases the inter-GMR current. However, the latter is accompanied by a modification of the voltage dependence of $\beta$, in particular the position and height of its maximum.  
As follows from Eq. (29), the variations of the GNR width 
can not be conditionally considered as unsubstantial if
$$
\frac{< J > - J}{J} \lesssim 10\%. 
$$
This yields the condition

\begin{eqnarray}\label{eq30}
\frac{w}{W} < \frac{2V^2}{3V^2_{tunn}}\sqrt{\ln 1.1}.
\end{eqnarray}
For the voltages corresponding to the maximal value of $\beta$ ($V \sim 0.3$~ V and $V \sim 0.1$~V) for $\Delta = 100$ meV ($V_{tunn} \simeq 0.5$~V) and $\Delta = 50$~meV ($V_{tunn}\simeq 0.2$~V), respectively,  inequality~(30) yields $w/W \lesssim (5- 7)\%$.

A larger spread in the GNR width can lead to a marked increase in ${\cal F} $
and $< J >$. The latter might be undesirable for THz detectors,
as it can lead to 
 excessive dark current noises. The effect of the GNR width variations along them
can be  essential only when their scale comparable to  the tunneling length $x_{tunn}$, i.e., in the case of relatively short-scale variations.

\section{Comments}
The GMR  "blade-like shape" approach leading to the electric-field divergence 
at the GMR edges [see Eq.~(3)] is justified because of the GMR thinness ($\sim 0.4$ nm)  compared to
the tunneling length $x_{tunn}$, which according to Eq.~(7) is about  several nanometers.

Apart from the relatively strong nonlinearity of the current-voltage characteristics due to   the blade-like GMRs providing pronounced nonlinear potential distributions in the GNRs,
the THz detectors and frequency multipliers on their base
  can exhibit additional advantages associated with lowered inter-GMR
differential resistance $R \propto 1/\sigma$. This can result in a decreased  time of the GMR recharging $\tau_{RC} \propto C_{GMR}/\sigma$.

As mentioned above, the 
dc component of the carrier temperature $T$ is primarily determined by the inter-GMR current: the electrons injected from the n-GMR into the p-GMR and holes  injected from the p-GMR into the n-GMR bring the energy $eV$. This can provide  substantial heating of the respective 2DHS and 2DES. Moreover, 
the inter-GMR current-voltage characteristics can become as S-shaped (the effect of thermal hot-carrier breakdown~\cite{25}). But  the voltages, at which the parameters $\beta$ and $\gamma$ exhibit maxima, are smaller than the threshold voltages of the thermal breakdown 
(as considered in Ref.25, they
are about  1 -- 2 V). However, the thermal hot-carrier breakdown
in the GMR/GNR/GMR metasurfaces with tunneling injection
requires a separate study.

In the case of the geometry of the devices under consideration with the blade-like GMRs, the flight-time factor  frequency dependence (associated with the carrier delay in the GNRs) is given by ~\cite{40,41} 

\begin{eqnarray}\label{eq31}
F_{\omega} \propto \frac{\sin(\omega\tau_{fl})}{(\omega\tau_{fl})} J_0(\omega\tau_{fl}),
\end{eqnarray}
where $\tau_{fl} = L/v_W$ and $J_0(\xi)$ is the Bessel function. In particular, Eq.~(31)  implies that the flight-time delay affects the  responsivity of the detectors  ($F_{\omega} < 1/\sqrt{2}$) using the rectification mechanism with $L = 25$~nm 
 only at  fairly high frequencies: $\omega/2\pi \gtrsim 5$~THz. If the carrier transport in the GNRs is substantially limited by the scattering processes, the responsivity roll-off can occur at  markedly lower frequencies. 

We disregarded contributions to the inter-GMR current  of the
carriers with  energy exceeding the energy barrier height $\Delta$, i.e., the thermionic current in comparison to the  carrier tunneling under the barriers near the GMR/GNR and GNR/GMR interfaces. This is justified if

\begin{eqnarray}\label{eq32}
\exp\biggl[-\biggl(\frac{V_{tunn}}{V}\biggr)^2\biggr] \gg 
\exp\bigg(-\frac{\Delta}{k_BT}\biggr).
\end{eqnarray}
Using Eq.~(16), this condition can be rewritten as

\begin{eqnarray}\label{eq33}
\frac{eV}{\Delta} > \sqrt{\frac{2\pi^2Lk_BT}{3\hbar\,v_W}}.
\end{eqnarray}
At $T = 100 - 300$~K, the latter inequality gives $eV/\Delta > 1.6 -  2.7$. As seen from Figs.  3 and 4, in the most interesting voltage range, where the parameter $\beta$ exhibits a pronounced 
maximum, the latter inequality is satisfied.
At elevated temperatures, the thermionic current in the GMR/GNR/GMR metasurfaces under consideration can be comparable to or even exceed the tunneling current. However, at the voltages in question, the thermionic  component associated with relatively hot carriers is virtually independent of the voltage, i.e., this current is saturated. Due to this, the thermionic component does not affect
the parameter $\beta$.  

\section{Conclusions}

We studied  the lateral tunneling in the  metasurfaces consisting of the interdigital lateral arrays of the  GMRs connected by the GNR networks   and analyzed its effect  
on the current-voltage characteristics and their nonlinear properties.
We demonstrated that:\\
- The blade-like geometry of the GMRs promotes an increase in the parameter $\beta$ characterizing the tunneling current-voltage characteristics. This is due to a stronger thinning of the tunneling length of the electrons and holes with increasing inter-GMR voltage.\\
- The voltage dependence of the parameter $\beta$ exhibits pronounced maximum at a certain voltage depending on the barrier height at the GMR/GNR and GNR/GMR interfaces;\\
- The higher voltage sensitivity of the nonlinearity parameter $\beta$
in the metasurfaces with essentially nonlinear potential distribution along the GNRs 
can enable a multiple increase in the  detector responsivity and frequency doubling efficiency;\\
 - Due to a stronger voltage dependence of the tunneling length, the inter-GMR tunneling current can exhibit an elevated sensitivity to the carrier temperature in the GMR and, hence, relatively large values of parameter $\gamma$;
- The  spread in the GNR widths affects the GMR/GNR/GMR metasurface electrical properties  
 and the characteristics of the devices on their base. 
 However, the pertinent effect is rather limited, at least at the width spreads $\lesssim (5 -- 7 )\%$.\\

 These features of the GMR/GNR/GMR metasurfaces under consideration can be used for the enhancement (optimization) of the responsivity, frequency multiplication efficiency, and other characteristics of the THz devices based on such metasurfaces using the rectification and hot-carrier bolometric operation mechanisms.

\subsection{Acknowledgments}

VR is grateful to Prof. A. A. Varlamov (CNR-SPIN, Italy) for fruitful discussions and critical comments.
A part of this research was supported by the Frontier Research Institute for Interdisciplinary Science, Tohoku University, ROHM joint research program, and  JSPS KAKENHI Grants Nos.  JP25K01281 and JP25K22093.
The work by TO at
ENSEMBLE3 Ltd. was supported under the International
Research Agenda program of the Foundation for Polish
Science (FENG.02.01-IP.05-0044/24), the European Union
through the Horizon 2020 Teaming for Excellence program
(GA No. 857543), and the Polish Ministry of Science and
Higher Education Center of Excellence project under the
Horizon 2020 program (No. MEiN/2023/DIR/3797).

\end{document}